\documentclass[aps,prd,onecolumn,notitlepage,preprint,superscriptaddress]{revtex4-2}

\usepackage{longtable}
\usepackage{graphicx}
\usepackage{epstopdf}
\usepackage{amsmath}
\usepackage[section]{placeins}
\usepackage{slashed}
\usepackage{color}
\usepackage{soul}
\usepackage{appendix}
\usepackage{placeins}
\usepackage[utf8]{inputenc}
\usepackage{pstricks}
\usepackage{multirow}
\usepackage{hyperref}
\usepackage{subfigure}
\usepackage{epsfig}
\usepackage{cancel}
\usepackage{braket}
\usepackage[normalem]{ulem} 
\usepackage{longtable,booktabs}

\usepackage{tikz}
\usetikzlibrary{decorations.pathmorphing,decorations.markings,arrows.meta,calc}
\tikzset{pscalar/.style={dashed, thick}, vector/.style={decorate, decoration={snake, amplitude=1.4pt, segment length=5pt}, thick}, heavy/.style={double, double distance=1.2pt, thick}, blob/.style={circle, draw, thick, fill=gray!25, minimum size=9mm}, vtx/.style={circle, fill, inner sep=1.3pt}
}

\begin{document}
\raggedbottom

\title{
Two scalars, two mechanisms, one picture: \(\chi_{c0}(3930)\) and \(\chi_{c0}(3960)\)
}
\author{F.C. Sobrinho}
\affiliation{Instituto de F\'\i{}sica, Universidade de S\~ao Paulo,
Rua do Mat\~ao 1371 - CEP 05508-090,
Cidade Universit\'aria, S\~ao Paulo, SP, Brazil}
\affiliation{Departamento de F\'\i{}sica Te\'orica and IFIC, Centro Mixto Universidad de Valencia-CSIC,
Institutos de Investigaci\'on de Paterna, 46071 Valencia, Spain}

\author{K.P. Khemchandani}
\affiliation{Universidade Federal de S\~ao Paulo,
CEP 01302-907, S\~ao Paulo, SP, Brazil}

\author{A. Mart\'\i{}nez Torres}
\affiliation{Instituto de F\'\i{}sica, Universidade de S\~ao Paulo,
Rua do Mat\~ao 1371 - CEP 05508-090,
Cidade Universit\'aria, S\~ao Paulo, SP, Brazil}

\author{F.S. Navarra}
\affiliation{Instituto de F\'\i{}sica, Universidade de S\~ao Paulo,
Rua do Mat\~ao 1371 - CEP 05508-090,
Cidade Universit\'aria, S\~ao Paulo, SP, Brazil}

\begin{abstract}
We present a study of coupled-channel interactions among open-charm mesons, considering systems composed of either two pseudoscalar mesons or two vector mesons. The aim of this work is to investigate the formation of scalar resonances in the mass region around $\chi_{c0}(3930)$, with the purpose of interpreting the structures observed in the invariant-mass distributions of the $D\bar D$ and $D_s\bar D_s$ systems. The formalism is inspired by previous studies of interactions between two pseudoscalar mesons and two vector mesons, investigated separately within the framework of Lagrangians based on hidden local gauge invariance where vector mesons are the gauge bosons of the theory. The novelty of the present approach lies in explicitly coupling these two sectors. We show that two states emerge, with masses around 3930 MeV and 3960 MeV, the former coupling predominantly to pseudoscalar mesons and the latter to vector mesons. The experimental data are well described by the contributions of these two states.
\end{abstract}
\maketitle
\newpage

\section{Introduction}
It can be said that  the existence of exotic hadrons has now been established beyond any doubt. With a large amount of experimental data having been published, settling the debate on the nature of such states is now an important challenge to be confronted in order to progress any further in deciphering strong interactions at low energies.  In this work, we focus on the state $X(3930)$ [nowadays denoted as $\chi_{c0}(3930)$]~\cite{ParticleDataGroup:2026aaa}, whose properties are a topic of current interest. It is important to mention that a collection of states with different labels, whose evidence has been found in the invariant masses of different systems, has been cataloged under the name of $\chi_{c0}(3930)$. Thus, it is unclear whether one or more states may have been indexed together. 

For example, Belle first reported an enhancement in the $J/\psi$-$\omega$ channel measured in $B$-decay, labeled $Y(3940)$~\cite{Belle:2004lle}. Later, Belle found a structure in the invariant mass of the same system but determined through $\gamma \gamma$ collisions, and  called it $X(3930)$~\cite{Belle:2009and} this time. The evidence for the same state was then confirmed in the $D^+ D^- $ system~\cite{LHCb:2020pxc}.  Next, LHCb observed a structure denoted as $X(3960)$ in the $D_s^+D_s^-$ invariant-mass distribution of the decay $B^+\to D_s^+D_s^-K^+$~\cite{LHCb:2022aki,LHCb:2022dvn}. This observation is also listed under $\chi_{c0}(3930)$~\cite{ParticleDataGroup:2026aaa}. The question that has been raised earlier~\cite{Bayar:2022dqa, Liu:2025wwx, Abreu:2023rye, Prelovsek:2020eiw, Wilson:2023anv, Wilson:2023hzu, Wilson:2026bhu}, and which we want to investigate further, is whether the states found with masses 3930~\cite{Belle:2004lle, Belle:2009and} and 3960~\cite{LHCb:2022aki, LHCb:2022dvn} have the same or different origin. It is relevant to study this topic, since experimental groups continue to investigate this energy region through production and decay processes. For instance, BESIII studied the $D_s^+D_s^-$ system in $e^+e^-\to\pi^+\pi^-D_s^+D_s^-$, exploring the region between 3.8 and 4.5 GeV~\cite{BESIII:2026zkg} but did not find any significant structure with the available statistics. The collaboration emphasized the need for higher-statistics measurements to be carried out in the future. Belle II also measured data on the decay $X(3930)\to\pi^0\chi_{c1}$ and found no significant signal~\cite{Belle-II:2026xdx}, suggesting that $\chi_{c0}(3930)$ does not have any isospin 1 contribution. For a review of hadron production in open-charm meson pairs at $e^+e^-$ colliders, see Ref.~\cite{Wang:2026rmp}. 

Lattice QCD studies provide complementary but not yet fully consistent information on the spectrum in this region. At $m_\pi\simeq280$ MeV, the authors of Ref.~\cite{Prelovsek:2020eiw} found three scalar states above $\chi_{c0}(1P)$, including a $D\bar D$ bound state, a broader $D\bar D$ resonance, and a state near the $D_s\bar D_s$ threshold, possibly associated with $\chi_{c0}(3930)$, as well as a possible tensor partner,  $\chi_{c2}(3930)$. In contrast, the Hadron Spectrum Collaboration found a single scalar and a tensor resonance near 4 GeV, with a large coupling to both $D\bar D$ and $D_s\bar D_s$, though with pion mass 391 MeV. The findings of the collaboration suggest that the enhancements in both channels may originate from a common scalar state~\cite{Wilson:2023hzu,Wilson:2023anv}. Their more recent study of $\eta_c\eta$--$D\bar D$ scattering with lighter pion masses (in the 239-330 MeV range) found no scalar state near the $D\bar D$/$D_s\bar D_s$ threshold, indicating that the discrepancy cannot be explained by the pion mass alone~\cite{Wilson:2026bhu}.  It is important to note that the lattice data from Ref.~\cite{Prelovsek:2020eiw} was reanalyzed~\cite{Shi:2024llv}, and the same conclusions were reached. Lattice calculations with lighter quark masses, which are being planned~\cite{Wilson:2026bhu}, should help to clarify this issue.

From the point of view of different models investigating coupled-channel dynamics, among open charm mesons, the authors of Ref.~\cite{Bayar:2022dqa} first investigated the interpretation of the state found in  the $D_s\bar D_s$ system~\cite{LHCb:2022aki,LHCb:2022dvn}.  In Ref.\cite{Bayar:2022dqa}, a formalism is developed on the basis of hidden local symmetry, and it is argued that both $D\bar D$ and $D_s\bar D_s$ sets of data can be described in terms of the excitation of a single state that lies below the threshold of $D_s\bar D_s$, around 3930 MeV, and that is generated by the coupled-channel dynamics of $D\bar D$-$D_s\bar D_s$.  A similar conclusion has been reached in Ref.~\cite{Ji:2022vdj} with a formalism based on heavy quark symmetry.
An attempt was made to simultaneously describe the structures seen in the data on the $D^+D^-$ and $D_s^+D_s^-$ invariant mass spectra through a quasipotential approach in Ref.~\cite{Ding:2023yuo}, although it was concluded that only one of the two could be fitted well. 
Recently, the hidden-charm spectrum has also been studied within the Born-Oppenheimer effective field theory~\cite{Brambilla:2026jqz} (see Ref.~\cite{Berwein:2024ztx} for details of the formalism). Two multiplets containing a $0^{++}$ state are found in this mass region, one predominantly charmonium and the other dominated by tetraquark/open-flavor components. The $\chi_{c0}(3930)$ and $\chi_{c0}(3960)$ are discussed as candidates for their scalar states, although the authors do not consider the assignment to be unique.
It is worth mentioning that other interpretations for $\chi_{c0}(3930)$ / $\chi_{c0}(3960)$ have also been proposed in the literature~\cite{Wan:2024dmi,Chen:2023eix}.

In this work, we present an alternative formalism to that of Refs.~\cite{Bayar:2022dqa,Ji:2022vdj}, where two pseudoscalar and two vector open charm mesons are treated as coupled channels. As we will show, we find that two  states are generated with total spin zero, one which couples strongly to the pseudoscalar-pseudoscalar (PP) channel and the other to the vector-vector (VV) channel. Together, the two states well describe the data available from Refs.~\cite{LHCb:2020pxc,LHCb:2022dvn,LHCb:2022aki}.
It is worth adding that another state, $X^*(3860)$, in the $D\bar D$ mass spectrum has been reported by the  Belle collaboration~\cite{Belle:2017egg}, though its status is unclear~\cite{Wang:2019evy,Deineka:2021aeu}. We have investigated the formation of such a state in our work but we do not find any evidence for it.

\section{The framework}
\subsection{The main idea}
In this manuscript we will show that an interpretation, alternative to that of Refs.~\cite{Bayar:2022dqa, Ji:2022vdj, Ding:2023yuo}, is plausible for the  structures found in the experimental data on $B$ decays to $K^+ D^+ D^-$~\cite{LHCb:2020pxc} and $K^+D_s^+ D_s^-$~\cite{LHCb:2022aki, LHCb:2022dvn}. Specifically, we find that coupled channel interactions considering both pseudoscalar and vector mesons, based on the models of Refs.~\cite{Bayar:2022dqa,Molina:2009ct} lead to the generation of two poles which can be identified with $\chi_{c0}(3930)$ and $\chi_{c0}(3960)$.  This may not come as a surprise if we recall that open charm pseudoscalar-pseudoscalar (PP) interactions generate a scalar state~\cite{Bayar:2022dqa} with mass around 3930 MeV, while vector-vector interactions~\cite{Molina:2009ct} also generate a scalar state with a similar mass. Naturally, coupling the two types of systems could lead to the continuation of the existence of two states from the coupled dynamics, with certain changes in the pole positions. To start with, we would like to discuss the formalism followed to determine the amplitudes. To be explicit, we consider $D\bar D$, $D_s\bar D_s$, $D^*\bar D^*$ and $D_s^*\bar D_s^*$ as coupled channels. To calculate the lowest order amplitudes for the PP systems, we follow Ref.~\cite{Bayar:2022dqa}, where $t$-channel exchange of vector mesons was considered [shown in Fig.~\ref{fig:amplitudes}(b)]. For VV interactions, following Ref.~\cite{Molina:2009ct}, we calculate a contact term and $t$-channel diagrams, shown in Figs.~\ref{fig:amplitudes}(c) and (d).

\subsection{Tree-level interactions}

With the focus on studying the properties of scalar states coupled to meson-meson systems, we consider the channels $D\bar D$, $D_s\bar D_s$, $D^*\bar D^*$ and $D_s^*\bar D_s^*$ in the isospin $I=0$ configuration and study the interactions in total spin $J=0$ obtained with $L=0$.
Since we follow Refs.~\cite{Bayar:2022dqa,Molina:2009ct} to write PP and VV interactions where a detailed study has already been carried out, we start with discussing the transition among the $PP$ and $VV$ interactions. We provide a summary of PP and VV amplitudes too in the following subsequent paragraphs.
\paragraph{$PP\leftrightarrow VV$ amplitudes}\mbox{} \\
 The lowest order amplitudes for this transition are calculated through the $t$-channel exchange of a vector meson. The vertices for the diagram are obtained from the Lagrangians based on hidden local symmetry of Refs.~\cite{Bando:1984ej, Bando:1987br}, as followed  in Refs.~\cite{Bayar:2022dqa,Molina:2009ct}.  To determine the $PP\leftrightarrow VV$ transition, one of the vertices to be determined is the anomalous $VVP$ vertex~\footnote{See Ref.~\cite{MartinezTorres:2014son} for more details on the definition and use of anomalous vertices.},
\begin{align}
  \mathcal{L}_{VVP}=\frac{g_{VVP}}{\sqrt2}\,\epsilon^{\mu\nu\alpha\beta}\,
  \mathrm{Tr}\bigl(\partial_\mu V_\nu\,\partial_\alpha V_\beta\,P\bigr),  \label{eq:lagrangians}
\end{align}
where the coupling 
\begin{equation}
  g_{VVP}=\frac{3\bar M_V^2}{16\pi^2 f_\pi^3}, \label{eq:couplings}
\end{equation}
with $\bar M_V$ being 
an average of the $\rho,\omega,K^*,\phi$ masses and $f_\pi=92.4$ MeV. In Eq.~(\ref{eq:lagrangians}),
 \begin{align}
P&=\left(\begin{array}{ccc}\frac{\pi^0}{\sqrt{2}}+\frac{\eta}{\sqrt{6}}&\pi^+&K^+\\\pi^-&-\frac{\pi^0}{\sqrt{2}}+\frac{\eta}{\sqrt{6}}&K^0\\K^-&\bar K^0&-\sqrt{\frac{2}{3}}\eta\end{array}\right),\nonumber\\
V_\mu&=\left(\begin{array}{ccc}\frac{\omega+\rho^0}{\sqrt{2}}&\rho^+&K^{*+}\\\rho^-&\frac{\omega-\rho^0}{\sqrt{2}}&K^{*0}\\K^{*-}&\bar K^{*0}&\phi\end{array}\right)_\mu,\label{PVB}
\end{align}
are matrices whose elements are the fields related to the particles.

 Denoting by $m_i$ ($m_f$) the mass of the two mesons in the initial (final) state, we write the propagator of a meson of mass $M_X$ exchanged in the $t$ channel as
\begin{equation}
  \label{eq:propagator}
  \mathcal P_X(t)=\frac{1}{t-M_X^2}
\end{equation}
  where $t$ is evaluated at the upper of the two thresholds,
 \begin{equation}
    \label{eq:approx}
  t(s)=m_i^2+m_f^2-2(E_1 E_3 - \vec p_1 \cdot \vec p_3)\to t_*=m_i^2+m_f^2-\frac{s_*}{2}=-\bigl|m_i^2-m_f^2\bigr|,
\end{equation}
with  $s_*=4\max(m_i,m_f)^2$. This follows because the two mesons of each pair have the same mass and, at the upper threshold, the heavier pair is at rest. The asterisk indicates that $s$ and $t$ are evaluated at that threshold. As argued in Ref.~\cite{Bayar:2022dqa}, these values remain a good approximation in the region close to it.
%

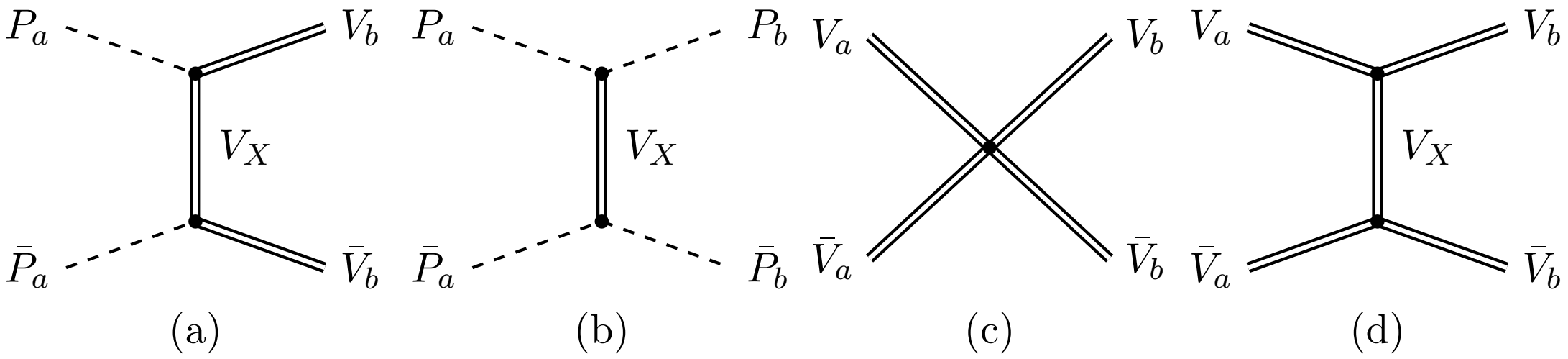
\begin{figure}[htbp]
\centering
\begin{tikzpicture}[scale=0.85]
    \begin{scope}
    \coordinate (v1) at (0,0.8); \coordinate (v2) at (0,-0.8);
    \draw[pscalar] (-1.4,1.3) -- (v1) node[pos=0,left]{$P_a$};
    \draw[heavy] (v1) -- (1.4,1.3) node[right]{$V_b$};
    \draw[pscalar] (-1.4,-1.3) -- (v2) node[pos=0,left]{$\bar P_a$};
    \draw[heavy] (v2) -- (1.4,-1.3) node[right]{$\bar V_b$};
    \draw[heavy] (v1) -- (v2) node[midway,right=2pt]{$V_X$};
    \node[vtx] at (v1){}; \node[vtx] at (v2){};
    \node at (0,-2.0){(a)};
  \end{scope}
  \begin{scope}[xshift=4.4cm]
    \coordinate (v1) at (0,0.8); \coordinate (v2) at (0,-0.8);
    \draw[pscalar] (-1.4,1.3) -- (v1) node[pos=0,left]{$P_a$};
    \draw[pscalar] (v1) -- (1.4,1.3) node[right]{$P_b$};
    \draw[pscalar] (-1.4,-1.3) -- (v2) node[pos=0,left]{$\bar P_a$};
    \draw[pscalar] (v2) -- (1.4,-1.3) node[right]{$\bar P_b$};
    \draw[heavy] (v1) -- (v2) node[midway,right=2pt]{$V_X$};
    \node[vtx] at (v1){}; \node[vtx] at (v2){};
    \node at (0,-2.0){(b)};
  \end{scope}
  \begin{scope}[xshift=8.6cm]
    \coordinate (c) at (0,0);
    \draw[heavy] (-1.3,1.2) node[left]{$V_a$} -- (c);
    \draw[heavy] (-1.3,-1.2) node[left]{$\bar V_a$} -- (c);
    \draw[heavy] (c) -- (1.3,1.2) node[right]{$V_b$};
    \draw[heavy] (c) -- (1.3,-1.2) node[right]{$\bar V_b$};
    \node[vtx] at (c){};
    \node at (0,-2.0){(c)};
  \end{scope}
  \begin{scope}[xshift=12.8cm]
    \coordinate (v1) at (0,0.8); \coordinate (v2) at (0,-0.8);
    \draw[heavy] (-1.4,1.3) node[left]{$V_a$} -- (v1);
    \draw[heavy] (v1) -- (1.4,1.3) node[right]{$V_b$};
    \draw[heavy] (-1.4,-1.3) node[left]{$\bar V_a$} -- (v2);
    \draw[heavy] (v2) -- (1.4,-1.3) node[right]{$\bar V_b$};
    \draw[heavy] (v1) -- (v2) node[midway,right=2pt]{$V_X$};
    \node[vtx] at (v1){}; \node[vtx] at (v2){};
    \node at (0,-2.0){(d)};
  \end{scope}
\end{tikzpicture}
\caption{Tree-level diagrams: (a) $P_a\bar P_a\to V_b\bar V_b$ through two anomalous $VVP$ vertices [Eq.~\eqref{eq:VPV}]; (b) vector exchange in $P_a\bar P_a\to P_b\bar P_b$ [Eq.~\eqref{eq:VPP}];
(c) contact and (d) vector exchange in $V_a\bar V_a\to V_b\bar V_b$ [Eq.~\eqref{eq:VVV}].
The exchanged vectors are $\rho,\omega,\phi,K^*$ and, in (b) and (d), $J/\psi$.}
\label{fig:amplitudes}
\end{figure}

With these ingredients, we find the amplitude for the process $P_a(p_1)\,\bar P_a(p_2)\to V_b(p_3,\varepsilon_3)\,\bar V_b(p_4,\varepsilon_4)$, proceeding through the exchange of a vector meson $V_X$ in the $t$ channel, as
\begin{equation}
  \label{eq:VPV-covariant}
  V^X_{ab}=-m_{V,b}^2\frac{g_{VVP}^2}{2}\,\mathcal C^X_{ab}\,\mathcal P_X(m_{P,a};m_{V,b})\bigl[\vec q^{\,2}\,\vec\varepsilon_3^{\,*}\cdot\vec\varepsilon_4^{\,*}-(\vec\varepsilon_3^{\,*}\cdot\vec q)(\vec\varepsilon_4^{\,*}\cdot\vec q)\bigr],
\end{equation} 
where $\mathcal P_X(m_{P,a};m_{V,b})=\mathcal P_X(t\to t_\ast)$ and the four-momentum $q=p_1-p_3=p_4-p_2$, as can be seen in Fig.~\ref{fig:amplitudes}(a) [with $t=q^2$]
which, after projection on $S$-wave,  gives [see Appendix~\ref{appendix:s-wave} for details]
\begin{equation}
  \label{eq:VPV}
  \bigl[V^{PP\to VV}_{\rm ch}\bigr]_{ab}={-\frac{g_{VVP}^2}{3}}\,p_a^2\,m_{V,b}^2
  \sum_{X=\rho,\omega,\phi,K^*}\mathcal{C}^X_{ab}\,\mathcal P_X(m_{P,a};m_{V,b}),
\end{equation}
where the subscript ``ch'' indicates that the amplitude is deduced in the charge basis. Here, $ p_a^2=\frac s4-m_{P,a}^2$ and  the summation implies that the exchange of different mesons has been summed to get the amplitude.

Writing the channels in the order $D^0\bar D^0,D^+D^-,D_s^+D_s^-,D^{*0}\bar D^{*0},D^{*+}D^{*-},D_s^{*+}D_s^{*-}$, the  coefficient matrix $C^X$ in Eq.~(\ref{eq:VPV}) is  written as
\begin{equation*}
  \mathcal C^{\rho}=\begin{pmatrix}\tfrac12&1&0\\1&\tfrac12&0\\0&0&0\end{pmatrix},\;
  \mathcal C^{\omega}=\begin{pmatrix}\tfrac12&0&0\\0&\tfrac12&0\\0&0&0\end{pmatrix},\;
  \mathcal C^{\phi}=\begin{pmatrix}0&0&0\\0&0&0\\0&0&1\end{pmatrix},\;
  \mathcal C^{K^*}=\begin{pmatrix}0&0&1\\0&0&1\\1&1&0\end{pmatrix}.
\end{equation*}

For example, the amplitude for $a = D^0\bar D^0$ going to $b = D^{*+}D^{*-}$ is
\begin{align}
    \bigl[V^{PP\to VV}_{\rm ch}\bigr]_{D^0\bar D^0\to D^{*+}D^{*-}}&=-\frac{g_{VVP}^2}{3}\,p_{D^0\bar D^0}^2\,m_{V,D^{*+}D^{*-}}^2
  \sum_{X=\rho,\omega,\phi,K^*}\mathcal{C}^X_{ab}\,\mathcal P_X(m_{P,D^0\bar D^0};m_{V,D^{*+}D^{*-}})\\
  &=+\frac{g_{VVP}^2}{3}\,
  \frac{\bigl(s/4-m_{D^0}^2\bigr)\,m_{D^{*+}}^2}{M_\rho^2+m_{D^{*+}}^2-m_{D^0}^2}.
\end{align}
Only the exchange of a charged $\rho$ contributes to this process, with  $\mathcal C^{\rho}_{ab}=1$, while $\mathcal C^{\omega}_{ab}=\mathcal C^{\phi}_{ab}=\mathcal C^{K^*}_{ab}=0$. In the approximation given by Eq.~(\ref{eq:approx}),  $t_*=-(m_{D^{*+}}^2-m_{D^0}^2)$ and $\mathcal P_\rho=1/(t_*-M_\rho^2)=-1/(M_\rho^2+m_{D^{*+}}^2-m_{D^0}^2)$, since the upper threshold of the transition is that of $D^{*+}D^{*-}$.

The same amplitudes can be written in the isospin bases as 
\begin{equation}
  \label{eq:projection}
  V^{PP\to VV}=P_{I=0}\,V^{PP\to VV}_{\rm ch}\,P_{I=0}^{T},\qquad
  P_{I=0}=\begin{pmatrix}\tfrac1{\sqrt2}&\tfrac1{\sqrt2}&0\\0&0&1\end{pmatrix},
\end{equation}

Finally, we must mention that we considered the exchange of a pseudoscalar meson as well and obtained a negligible contribution in agreement with the results found in Ref.~\cite{Aceti:2014uea}.


\paragraph{$PP\to PP$.}\mbox{} \\
For the $PP$ interaction we follow Ref.~\cite{Bayar:2022dqa}, where the $D\bar D$--$D_s\bar D_s$ system is studied with the hidden local symmetry approach. The interaction proceeds through the $t$-channel exchange of a vector meson [Fig.~\ref{fig:amplitudes}(b)], with the $PPV$ vertex given by
\begin{equation}
  \label{eq:Lppv}
  \mathcal L_{PPV}=-i\,g_{PPV}\,\mathrm{Tr}\bigl(V^\mu[P,\partial_\mu P]\bigr),\qquad
  g_{PPV}=\frac{M_\rho}{2f_\pi},
\end{equation}
where $P$ and $V$ are the $SU(4)$ matrices of the pseudoscalar and vector mesons. With incoming $P_a(p_1)\bar P_a(p_2)$ and outgoing $P_b(p_3)\bar P_b(p_4)$, 
and the propagator written in terms of $t_*$,  the isoscalar amplitude has the generic form
\begin{equation}
  \label{eq:VPP}
  V^{PP}_{ij}=\frac{g_{PPV}^2}{2}\,\bigl(3s-2m_i^2-2m_j^2\bigr)
  \sum_{X}C^{X}_{ij}\,\mathcal P_X(m_i;m_j),
\end{equation}
where the coefficient matrices $C^X$ are (in the isospin basis)
\begin{equation}
  \label{eq:CPP}
  C^{\rho}=\begin{pmatrix}\tfrac32&0\\0&0\end{pmatrix},\;
  C^{\omega}=\begin{pmatrix}\tfrac12&0\\0&0\end{pmatrix},\;
  C^{J/\psi}=\begin{pmatrix}1&0\\0&1\end{pmatrix},\;
  C^{K^*}=\begin{pmatrix}0&\sqrt2\\\sqrt2&0\end{pmatrix},\;
  C^{\phi}=\begin{pmatrix}0&0\\0&1\end{pmatrix}.
\end{equation}
For the diagonal processes, both pairs have the same mass and $t_*=0$, while for the $K^*$ exchange in $D\bar D\to D_s\bar D_s$~\cite{Bayar:2022dqa}, $q^2=m_D^2-m_{D_s}^2$ at the $D_s\bar D_s$ threshold. As shown in Ref.~\cite{Bayar:2022dqa}, this reduction of $V_{12}$ by about $1/3$ is relevant to generate $X(3930)$, while $t=0$ approximation  misses the finding of this state in Ref.~\cite{Gamermann:2006nm}.

 It should be added that we neglect the $u$-channel diagram  since it is suppressed as mentioned in Ref.~\cite{Bayar:2022dqa}.
 
\paragraph{$VV\to VV$ ($J=0$).}\mbox{} \\
For the $VV$ interaction we follow Ref.~\cite{Molina:2009ct}, where the hidden-charm vector-vector interaction is studied near 4~GeV with the Lagrangian based on hidden local symmetry
\begin{equation}
  \label{eq:L3V}
  \mathcal L=-\frac14\,\mathrm{Tr}\bigl(V_{\mu\nu}V^{\mu\nu}\bigr),\qquad
  V_{\mu\nu}=\partial_\mu V_\nu-\partial_\nu V_\mu-ig_{PPV}[V_\mu,V_\nu].
\end{equation}
Its expansion contains a four-vector contact term [Fig.~\ref{fig:amplitudes}(c)] and a three-vector vertex, from which the authors of Ref.~\cite{Molina:2009ct} get the $t$-channel exchange of a vector meson [Fig.~\ref{fig:amplitudes}(d)]. 
The amplitudes obtained in the former work are  products of $\vec\varepsilon_1\cdot\vec\varepsilon_2$, $\vec\varepsilon_1\cdot\vec\varepsilon_3$, $\dots$, and their $J=0$ part is obtained with the spin projector~\cite{Molina:2009ct}
\begin{equation}
  \label{eq:spin-projector}
  \mathcal P^{(0)}=\frac13\,\varepsilon_i(1)\varepsilon_i(2)\,\varepsilon_j(3)\varepsilon_j(4).
\end{equation}
This gives (in the isospin basis)
\begin{equation}
  \label{eq:VVV}
  V^{VV}_{ij}=g_{PPV}^2\,K_{ij}+\frac{g_{PPV}^2}{2}\,\bigl(3s-2M_i^2-2M_j^2\bigr)
  \sum_{X}C^{X}_{ij}\,\mathcal P_X(M_i;M_j),
\end{equation}
\begin{equation}
  \label{eq:FVV}
  K=\begin{pmatrix}6&2\sqrt2\\2\sqrt2&4\end{pmatrix},
\end{equation}
where $M_1=m_{D^*}$ and $M_2=m_{D_s^*}$ are the vector masses and $C^X$ are the same coefficients of Eq.~\eqref{eq:CPP}.
Equations~\eqref{eq:VVV} and~\eqref{eq:FVV} are the  $J=0$, $I=0$ amplitudes for the $D^*\bar D^*$--$D_s^*\bar D_s^*$  channels of Ref.~\cite{Molina:2009ct}. The $s$-channel exchange of a vector meson and the exchange of open-charm vector mesons are found to be suppressed in Ref.~\cite{Molina:2009ct}.

\subsection{Bethe-Salpeter formalism}

The tree-level amplitude $V$ in the isospin basis (for which we have the channels $D\bar D$, $D_s\bar D_s$, $D^*\bar D^*$, and $D^*_s\bar D^*_s$),
\begin{align}
 \qquad
  V=\begin{pmatrix}V^{PP}&V^{PP\to VV}\\ (V^{PP\to VV})^T&V^{VV}\end{pmatrix}
\end{align}
is used to solve the Bethe--Salpeter equation in its factorized form,
\begin{equation}
  \label{eq:BS}
  T=\bigl[1-VG\bigr]^{-1}V,\qquad G=\mathrm{diag}(G_1,G_2,G_3,G_4),
\end{equation}
where $G_i$ is the loop function of channel $i$, with meson masses $m_{1i}$ and $m_{2i}$, regularized with dimensional regularization,
\begin{align}
  \label{eq:loop}
  G_i(s)=\frac{1}{16\pi^2}\Biggl\{&a_i(\mu)+\ln\frac{m_{1i}^2}{\mu^2}
  +\frac{m_{2i}^2-m_{1i}^2+s}{2s}\ln\frac{m_{2i}^2}{m_{1i}^2}
  +\frac{q_i}{\sqrt s}\Bigl[\ln\bigl(s-(m_{2i}^2-m_{1i}^2)+2q_i\sqrt s\bigr)
  \nonumber\\
  &+\ln\bigl(s+(m_{2i}^2-m_{1i}^2)+2q_i\sqrt s\bigr)
  -\ln\bigl(-s+(m_{2i}^2-m_{1i}^2)+2q_i\sqrt s\bigr)
  \nonumber\\
  &-\ln\bigl(-s-(m_{2i}^2-m_{1i}^2)+2q_i\sqrt s\bigr)\Bigr]\Biggr\},
\end{align}
with $q_i=\lambda^{1/2}(s,m_{1i}^2,m_{2i}^2)/(2\sqrt s)$, $\mathrm{Im}\,q_i\ge0$, and
$\mu=1500$~MeV. The subtraction constants $a_i(\mu)$ are fitted to the data and the values obtained are equivalent to three-momentum cutoffs between $q_{\max}\sim 550-1000$~MeV.
The second Riemann sheet is reached through
\begin{equation}
  \label{eq:sheetII}
  G_i^{II}=G_i^{I}+\frac{i\,q_i}{4\pi\sqrt s},
  \qquad \text{for }\ \mathrm{Re}\sqrt s>m_1+m_2,\ \ \mathrm{Im}\sqrt s<0 .
\end{equation}
Poles are zeros of $\det(1-VG)$ in the complex $\sqrt s$ plane. Near a pole, the amplitudes can be written as
\begin{equation}
  T_{ij}(s)\simeq\frac{g_i\,g_j}{s-s_p}
  \end{equation}
  and the residues can be calculated as 
 \begin{equation}   \label{eq:residue}
  g_r^2=\frac{1}{2\pi i}\oint ds\,T_{rr}(s),\qquad
  g_i=g_r\lim_{s\to s_p}\frac{T_{ri}(s)}{T_{rr}(s)},
 \end{equation}
where $r$ is the channel to which the resonance couples the most.

\subsection{Production in $B^+\to K^+f\bar f$}
To describe the experimental data~\cite{LHCb:2020pxc, LHCb:2022aki, LHCb:2022dvn} on the decays $B^+\to K^+D^+D^-$ and $B^+\to K^+D_s^+D_s^-$, we extend the production mechanism of Ref.~\cite{Bayar:2022dqa} to include the two vector-vector channels in the intermediate loops. We provide here a short summary and the details of the extension, which corresponds to having more channels in the intermediate loops. 

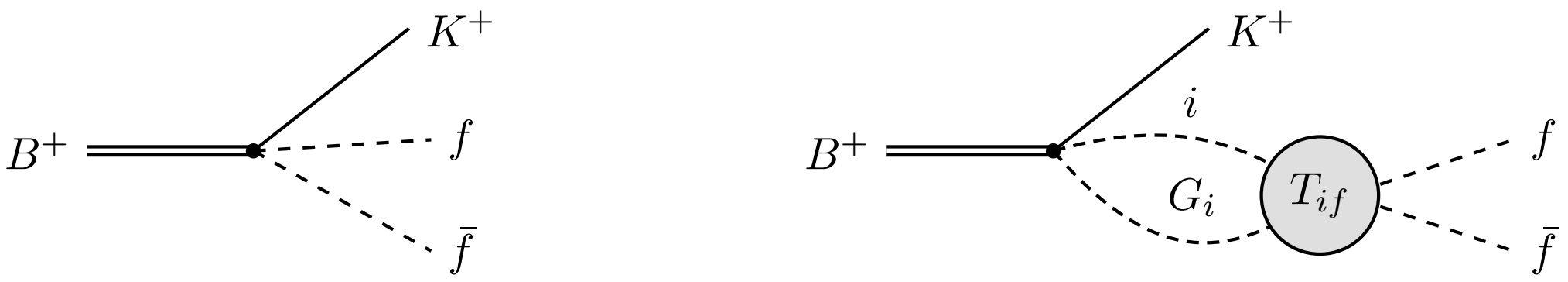
\begin{figure}[htbp]
\centering
\begin{tikzpicture}[scale=0.95]
  \begin{scope}
    \coordinate (b) at (0,0);
    \draw[heavy] (-1.5,0) node[left]{$B^+$} -- (b);
    \draw[thick] (b) -- (1.4,1.1) node[right]{$K^+$};
    \draw[pscalar] (b) -- (1.6,0.1) node[right]{$f$};
    \draw[pscalar] (b) -- (1.6,-0.9) node[right]{$\bar f$};
    \node[vtx] at (b){};
  \end{scope}
  \begin{scope}[xshift=7.2cm]
    \coordinate (b) at (0,0);
    \coordinate (t) at (2.4,-0.4);
    \draw[heavy] (-1.5,0) node[left]{$B^+$} -- (b);
    \draw[thick] (b) -- (1.4,1.1) node[right]{$K^+$};
    \draw[thick, dash pattern=on 3pt off 2pt] (b) .. controls (0.9,0.25) and (1.6,0.2) .. (t)
       node[pos=0.5,above=1pt]{$i$};
    \draw[thick, dash pattern=on 3pt off 2pt] (b) .. controls (0.9,-1.05) and (1.6,-1.0) .. (t);
    \node at (1.25,-0.42){$G_i$};
    \node[blob] (T) at (t){$T_{if}$};
    \draw[pscalar] (T.east) ++(0,0.1) -- ++(1.2,0.4) node[right]{$f$};
    \draw[pscalar] (T.east) ++(0,-0.1) -- ++(1.2,-0.4) node[right]{$\bar f$};
    \node[vtx] at (b){};
  \end{scope}
\end{tikzpicture}
\caption{Production of the final pair $f\bar f=D^+D^-$ or $D_s^+D_s^-$ in
$B^+\to K^+f\bar f$: direct term and rescattering through the four coupled
channels $i$, Eq.~\eqref{eq:production}. The weights $h_i^{(f)}$ are given in
Eq.~\eqref{eq:weights}.}
\label{fig:production}
\end{figure}

Following Ref.~\cite{Bayar:2022dqa}, the amplitude for the $B$-decay leading to a final state $K^+f\bar f$, with $f\bar f=\left\{D^+ D^-,~ D_s^+ D_s^- \right\}$,  and having the invariant mass $M=M_{f\bar f}$, is written as 
\begin{equation}
  \label{eq:production}
  \mathcal A_f(M)=C\Bigl[1+\sum_{i}h_i^{(f)}\,G_i(M)\,T_{if}(M)\Bigr],
\end{equation}
 where the tree-level (shown in the left hand panel of Fig.~\ref{fig:production}) is parameterized as $C$, a  constant. 
The summation in Eq.~(\ref{eq:production}) runs over possible channels that can be produced in the intermediate states (shown in the right hand panel of Fig.~\ref{fig:production}). These channels are: 
$D^+ D^-, D^0 \bar D^0,~ D_s^+D_s^-,~D^{*+}D^{*-},~ D^{*0} \bar D^{*0},~D_s^{*+} D_s^{*-}$. Considering that the diagonal transitions $t_{D^{(*)+} D^{(*)-}\to D^{(*)+} D^{(*)-}\ }$ are equal to those for $t_{D^{(*)0} \bar D^{(*)0}\to D^{(*)0} \bar D^{(*)0}\ }$, Eq.~(\ref{eq:production}) can be written in terms of quantities in the isospin basis as 
\begin{align}
  \label{eq:production2}
  \mathcal A_{f=D^+D^-}(M)&=C\Bigl[1+ h_{D\bar D}^{(f)}\,G_{D\bar D}(M)\,T_{D\bar D\to D\bar D}(M) + h_{D_s\bar D_s}^{(f)}\,G_{D_s\bar D_s}(M)\,T_{D_s\bar D_s\to D\bar D}(M) \nonumber \\
  &+ h_{D^*\bar D^*}^{(f)}\,G_{D^*\bar D^*}(M)\,T_{D^*\bar D^*\to D\bar D}(M) + h_{D^*_s\bar D^*_s}^{(f)}\,G_{D^*_s\bar D^*_s}(M)\,T_{D^*_s\bar D^*_s\to D\bar D}(M)\Bigr].
\end{align}
A similar equation is obtained for the final state $K^+D_s\bar D_s$. The weights $h_i^{(f)}$, associated with the $f$th final state (i.e., $K^+D\bar D$ or $K^+D_s\bar D_s$), for the intermediate channels in the order shown in Eq.~(\ref{eq:production2}) are 
\begin{equation}
  \label{eq:weights}
  h^{(D_s\bar D_s)}=\bigl(\sqrt2,\;1,\;\sqrt2\,\beta_V,\;\beta_V\bigr),\qquad
  h^{(D\bar D)}=\frac{1}{\sqrt2}\,h^{(D_s\bar D_s)},
\end{equation}
where $\beta_V=e^{i\phi_V}$ is the relative phase of the production of two vector mesons with respect to two pseudoscalars, which originates in the hadronization mechanism~\cite{Brandao:2025cli}. Usually, constructive, i.e., $\phi_V=0$, or destructive, i.e., $\phi_V=\pi$, interference is considered. Here, we take $|\beta_V|=1$ and fit the phase $\phi_V$ accounting for a more general interference pattern.

The invariant-mass distribution is calculated as 
\begin{equation}
  \label{eq:dGdM}
  \frac{d\Gamma_f}{dM}=\frac{p_K\,\tilde p_f}{(2\pi)^3\,4M_B^2}\,\bigl|\mathcal A_f(M)\bigr|^2,
  \end{equation}
  where 
  \begin{equation}
  p_K=\frac{\lambda^{1/2}(M_B^2,m_K^2,M^2)}{2M_B},\quad
  \tilde p_f=\frac{\lambda^{1/2}(M^2,m_f^2,m_f^2)}{2M}.
 \end{equation}

\section{Results and discussions}
\label{sec:results}
With the details of the formalism established in the previous section, we can now start discussing the results obtained in this work. 

Before starting, however, we would like to summarize the results found in previous works based on meson-meson coupled channel interactions studying $\chi_{c0}(3930)/\chi_{c0}(3960)$. To start with, we find it useful to recall that the $D\bar D$-$D_s\bar D_s$ interaction was obtained with a contact interaction in Ref.~\cite{Gamermann:2006nm}, which is equivalent to taking the $t\to0$ limit in the propagator corresponding to the exchanged vector-meson in the $t$-channel.  It was found in this former work that in the $I=0$, $J=0$ sector, only one state, below the $D\bar D$ threshold, appears. 
More recently, the authors of Ref.~\cite{Bayar:2022dqa} noticed that, if the nondiagonal potential $V_{12}$ connecting $D\bar D$ and $D_s\bar D_s$ is switched off, they find two distinct poles: one  bound state strongly coupled to $D\bar D$  and the other one strongly coupled to $D_s\bar D_s$, for values of the subtraction constants $a_{D\bar D}=-1.0$ and $a_{D_s\bar D_s}=-1.58$. Further, the authors of Ref.~\cite{Bayar:2022dqa} found that if $V_{12}$ is restored assuming $t=0$, the $D_s\bar D_s$ bound state disappears, while avoiding the  $t=0$ approximation led to a reduction of $V_{12}$ to about $70\%$ of its strength, which  is enough to recover the state~\cite{Bayar:2022dqa}. 

To see this, the authors of Ref.~\cite{Bayar:2022dqa} consider the transition $D(p_1)\bar D(p_2)\to D_s(p_3)\bar D_s(p_4)$ at the $D_s\bar D_s$ threshold, $\sqrt s=2m_{D_s}$, where $p_3=(m_{D_s},\vec 0)$ and $p_1=(E_D,\vec p)$, with $E_D=\sqrt s/2=m_{D_s}$. The Mandelstam variable $t$ is then
\begin{equation}
  \label{eq:t-DDs}
  t=(p_1-p_3)^2=m_D^2+m_{D_s}^2-2E_D\,m_{D_s}=m_D^2-m_{D_s}^2,
\end{equation}
which precisely motivated our definition of $t_*$ given in Eq.~\eqref{eq:approx} for $m_i=m_D$ and $m_f=m_{D_s}$. As a consequence, the $K^*$ propagator in $V_{12}$ changes with respect to the $t\to 0$ limit as
\begin{equation}
  \label{eq:Kstar-reduction}
  \frac{\mathcal P_{K^*}(t_*)}{\mathcal P_{K^*}(0)}=\frac{M_{K^*}^2}{M_{K^*}^2+m_{D_s}^2-m_D^2}\simeq0.67,
\end{equation}
that is, the transition potential is reduced by about one third with respect to the $t=0$ approximation, which is the reduction needed to generate the state below the $D_s\bar D_s$ threshold and that can be identified with $\chi_{c0}(3930)$~\cite{Bayar:2022dqa}. For the diagonal transitions, however, $q^0=0$ and $\vec q\simeq0$ near threshold, leading the approximation $-1/M_X^2$ for the propagator to continue being valid.

In our model, we adopt the same prescription for all the $t$-channel propagators present in the $PP\to PP$, $PP\leftrightarrow VV$ and $VV\to VV$ kernels, Eqs.~\eqref{eq:VPV}, \eqref{eq:VPP} and \eqref{eq:VVV}, with each nondiagonal transition evaluated at the upper threshold involved. Since Eq.~\eqref{eq:approx} is exact only at threshold, we estimate the uncertainty associated with this approximation by varying $t_*$ by $\pm5\%$,
\begin{equation}
  \label{eq:lambda}
  \mathcal P_X^{(\lambda)}(m_i;m_f)=\frac{1}{\lambda\,t_*-M_X^2},\qquad \lambda=0.95,\;1,\;1.05,
\end{equation}
where $\lambda=1$ corresponds to the model of Ref.~\cite{Bayar:2022dqa} and $\lambda=0$ to the $t\to 0$ limit. 

\begin{figure}[h!]
\centering
\setlength{\subfigtopskip}{0pt}
\setlength{\subfigbottomskip}{0pt}
\subfigure[]{\includegraphics[width=0.45\textwidth]{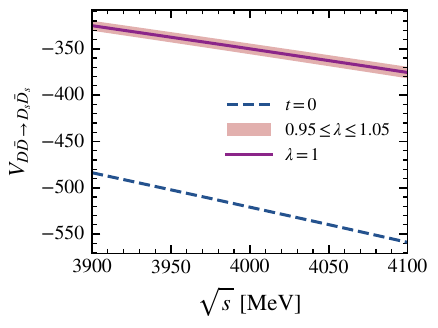}}\hspace{0.02\textwidth}
\subfigure[]{\includegraphics[width=0.45\textwidth]{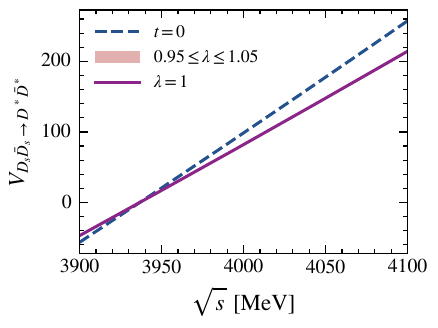}}\\
\subfigure[]{\includegraphics[width=0.45\textwidth]{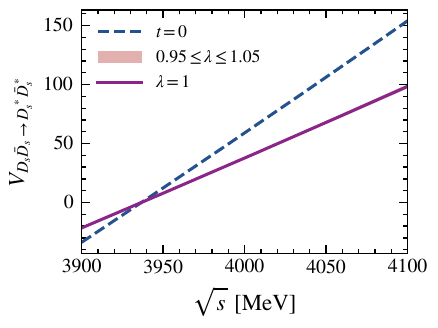}}\hspace{0.02\textwidth}
\subfigure[]{\includegraphics[width=0.45\textwidth]{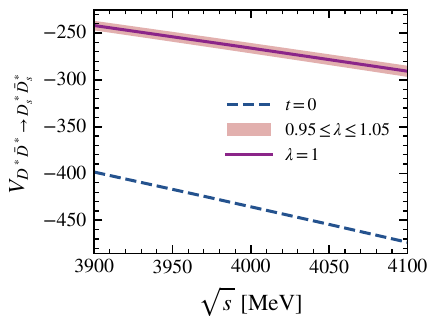}}
\caption{Transition potentials  for (a) $D\bar D\to D_s\bar D_s$, (b) $D_s\bar D_s\to D^*\bar D^*$, (c) $D_s\bar D_s\to D_s^*\bar D_s^*$ and (d) $D^*\bar D^*\to D_s^*\bar D_s^*$, obtained from Eqs.~\eqref{eq:VPP}, \eqref{eq:VPV} and \eqref{eq:VVV} in the $t=0$ limit (dashed) and with Eq.~\eqref{eq:lambda} (solid, $\lambda=1$). The band, more visible in panels (a) and (d), corresponds to $0.95\leq\lambda\leq1.05$.}
\label{fig:potentials}
\end{figure}

Figure~\ref{fig:potentials} shows 
the nondiagonal transition potentials obtained in the $t\to 0$ limit and with Eq.~\eqref{eq:lambda}. As in Ref.~\cite{Bayar:2022dqa}, we can see that a nonzero transferred momentum reduces the strength of the $D\bar D\to D_s\bar D_s$ potential, and a reduction, of different size, is also found for the $D_s\bar D_s\to D^*\bar D^*$, $D_s\bar D_s\to D_s^*\bar D_s^*$ and $D^*\bar D^*\to D_s^*\bar D_s^*$ transitions. The $\pm5\%$ variations of $t_*$ produce small changes in the potentials.

\begin{figure}[htbp]
\centering
\subfigure[]{\includegraphics[width=0.5\textwidth]{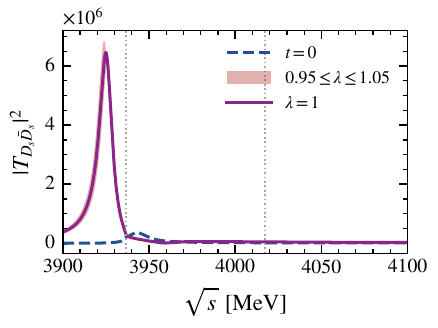}}\hfill
\subfigure[]{\includegraphics[width=0.5\textwidth]{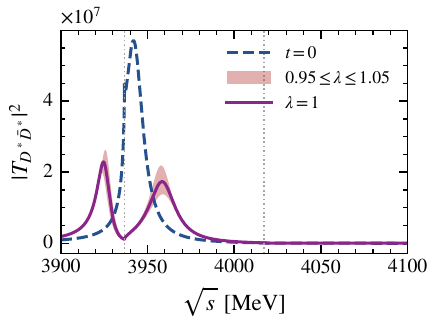}}
\caption{Modulus squared amplitudes as a function of the total energy for (a) $D_s\bar D_s$ and (b) $D^*\bar D^*$, obtained in the $t\to 0$ limit and without this approximation, varying $\lambda$ in the range $1.0\pm0.05$ in Eq.~\eqref{eq:lambda}. The dotted vertical lines mark the $D_s\bar D_s$ and $D^*\bar D^*$ thresholds.}
\label{fig:t2}
\end{figure}

Next, we show, in Fig.~\ref{fig:t2}, the modulus squared amplitudes for the $D_s\bar D_s$ and $D^*\bar D^*$ channels obtained by solving the Bethe-Salpeter equation in a coupled channel approach. We show these amplitudes specifically since they are used as inputs to calculate the invariant mass distributions to be compared with the experimental data obtained by LHCb~\cite{LHCb:2020pxc, LHCb:2022aki, LHCb:2022dvn}.

It can be seen that when the momentum transfer is neglected, a single peak appears in both amplitudes around 3940 MeV (see dashed lines in Fig.~\ref{fig:t2}). The former can be identified with the $0^+$ state generated by the dynamics of two vector mesons  in Ref.~\cite{Molina:2009ct}, with mass 3943 MeV. However, when this approximation is dropped, two peaks appear in the $D^*\bar D^*$ amplitude shown by shaded bands in Fig.~\ref{fig:t2}.

\begin{figure}[h!]
\centering
\subfigure[]{\includegraphics[width=0.48\textwidth]{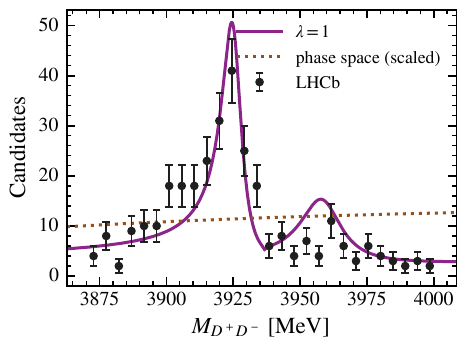}}\hfill
\subfigure[]{\includegraphics[width=0.48\textwidth]{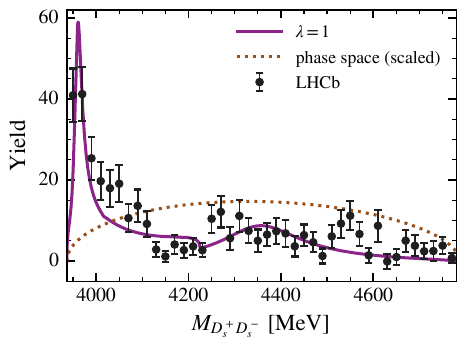}}
\caption{Results of the joint fit made to data available from the LHCb collaboration on the (a) $D^+D^-$~\cite{LHCb:2020pxc} and (b) $D_s^+D_s^-$~\cite{LHCb:2022aki,LHCb:2022dvn} spectra. The dotted curve shows the phase-space scaled for the purpose of comparison.}
\label{fig:joint}
\end{figure}

Before proceeding further we must provide the values of the parameters used to obtain these amplitudes. Initially we determined the amplitudes using the parameters of Refs.~\cite{Bayar:2022dqa,Molina:2009ct}. We give them in the third column of Table~\ref{tab:subtraction} for completeness. 
\begin{table}[h]
\centering
\begin{tabular}{lccc}
\hline\hline
Channel & This work & Previous works & Ref. \\
\hline
$D\bar D$            & $-1.02$ & $-1.00$           & \cite{Bayar:2022dqa} \\
$D_s\bar D_s$        & $-1.62$ & $-1.58$           & \cite{Bayar:2022dqa} \\
$D^*\bar D^*$        & $-1.31$ & $ -1.26$  & \cite{Molina:2009ct} \\
$D_s^*\bar D_s^*$    & $-1.40$ & $-1.26$  & \cite{Molina:2009ct} \\
\hline\hline
\end{tabular}
\caption{All the values of the subtraction constants given in this table are related to the regularization scale $\mu=1500$ MeV. We should recall the reader that the value $-2.07$ is used in Ref.~\cite{Molina:2009ct} at a different scale, $\mu=1000$ MeV.} 
\label{tab:subtraction}
\end{table}
The amplitudes with these parameters already describe the data but to further improve  the agreement between the model results and the experimental data~\cite{LHCb:2020pxc, LHCb:2022aki, LHCb:2022dvn}, we made a $\chi^2$-fit to the data. The results can be seen in Fig.~\ref{fig:joint}. 
The parameters of the fit are the subtraction constants needed to calculate the loop functions, the constant $C$ [of Eq.~(\ref{eq:production2})] and the unknown phase $\phi_v$ appearing in Eq.~\eqref{eq:weights} via $\beta_v$. It is important to mention that the values of the subtraction constants were allowed to vary in a small neighborhood around those used in the former works~\cite{Bayar:2022dqa,Molina:2009ct}. In fact, as can be seen in Table~\ref{tab:subtraction}, the values of the subtraction constants resulting from the fit are quite close to those used in the former works~\cite{Bayar:2022dqa,Molina:2009ct}. 
Finally, we must give the value of the angle $\phi_v$ which is found to be -1.93 radians ($\sim 249^\circ$). The fit to the 71 data points with six free parameters (see Appendix~\ref{sec:statistics}) gives $Q/\mathrm{d.o.f.}=135.3/65\simeq 2.1$. A reduced value close to 2 is acceptable for a model in which only six parameters, with the subtraction constants kept close to those of Refs.~\cite{Bayar:2022dqa,Molina:2009ct}, are used to describe two spectra over a wide energy range, and our amplitudes describe the data on the invariant masses of $D^+D^-$ and $D_s^+D_s^-$ reasonably well. The amplitudes shown in Fig.~\ref{fig:t2} are calculated with the parameters shown in the second column of Table~\ref{tab:subtraction}. It is needless to say that the amplitudes obtained with the parameters of the previous works, listed in the third column of Table~\ref{tab:subtraction}, are very similar since the parameter values are similar. One important point to be mentioned here is that the LHCb collaboration does not discuss the evidence of $\chi_{c0}(3960)$ in the mass distribution of the $D^+D^-$ system~\cite{LHCb:2020pxc}. In the later works of LHCb~\cite{LHCb:2022aki,LHCb:2022dvn}, it is mentioned that $\chi_{c0}(3930)$ and $\chi_{c0}(3960)$ might be related to the same state. However, the comparison of our results with the experimental data shown in Fig.~\ref{fig:joint}a suggests that it is possible to interpret that the data show evidence for $\chi_{c0}(3960)$. Data with better statistics on this mass spectra, specifically around 3960 MeV, can be useful in clarifying the issue. The bump-like structure near 4400~MeV in the $D_s^+D_s^-$ spectrum of Fig.~\ref{fig:joint}(b) does not correspond to a state, and it follows from the dip slightly above 4200~MeV, at the opening of the $D_s^*\bar D_s^*$ threshold.

\begin{figure}[h!] 
\centering
\includegraphics[width=0.6\textwidth]{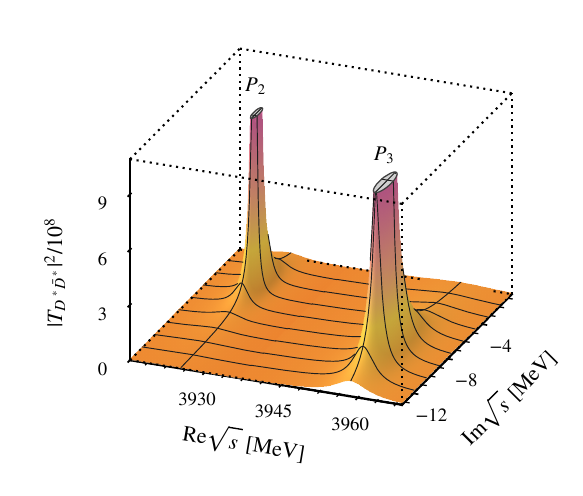}
\caption{$|T_{D^*\bar D^*}|^2$ in the complex energy plane depicting the poles related to the two states seen in Fig.~\ref{fig:t2}b. Here, we have labeled the two poles as $P_2$ and $P_3$, keeping in mind that a pole below the lowest threshold, related to $X(3700)$ also appears in the system.}
\label{fig:surface}
\end{figure}

\begin{figure}[h!]
\centering
\subfigure[]{\includegraphics[width=0.33\textwidth]{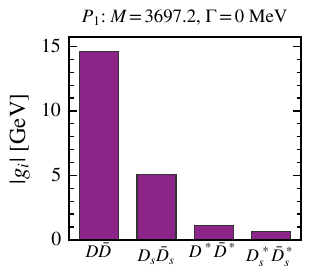}}\hfill
\subfigure[]{\includegraphics[width=0.33\textwidth]{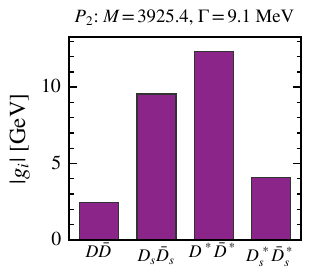}}\hfill
\subfigure[]{\includegraphics[width=0.33\textwidth]{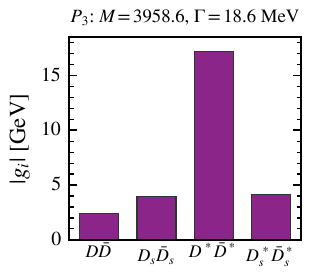}}
\caption{Modulus of the couplings [Eq.~\eqref{eq:residue}] of the poles (a) $P_1$, (b) $P_2$ and (c) $P_3$ to the four channels. The mass and width of the states labeled as $P_i$ are written on top of each panel.  Here $\lambda=1$ in Eq.~\eqref{eq:lambda}.}
\label{fig:couplings}
\end{figure}

Further, we have investigated the amplitudes analytically continued to the complex energy plane and we see that the two peaks seen on the real axis are related to poles. We show these poles in the ${D^*\bar D^*}$ amplitude in Fig.~\ref{fig:surface}.
At this point it is useful to explain why only one peak is seen clearly in the $D_s\bar D_s$ amplitude in Fig.~\ref{fig:t2}a, while two poles are clearly seen in Fig.~\ref{fig:surface}. It is because the higher mass state couples weakly to PP channels. We show, in Fig.~\ref{fig:couplings}, 
the couplings of the different channels to the two states seen in Fig.~\ref{fig:t2}, together with a state which appears below the lowest threshold, which can be related to $X(3700)$. Notice that the vertical axes in  Fig.~\ref{fig:couplings} are the moduli of the couplings for the channel labeled in the lower horizontal axes, while the mass and the width of the states are written on top of each panel.

It is interesting to compare our findings with those of Ref.~\cite{Brambilla:2026jqz}, where two scalar states are also expected in this mass region, though one is predominantly charmonium and the other is dominated by tetraquark/open-flavor components. Hidden-strange channels, such as $D_s\bar D_s$, are not included in that work and, as the authors point out, they may modify the mass, width and interpretation of the states.

Finally, we must mention that neither the $PP$ model of Ref.~\cite{Bayar:2022dqa} nor our model of this work consider channels with light mesons, into which the states can decay. The effect of adding these channels has been recently studied in Ref.~\cite{Ren:2026kai}, to fit $D^+D^-$ mass distributions up to $3800$~MeV. Three scenarios were considered in Ref.~\cite{Ren:2026kai} (see also Ref.~\cite{Xiao:2012iq}), and the corresponding poles are summarized in Table~\ref{tab:ren}. It can be seen that adding $\eta\eta$ increases the width of the state found in Ref.~\cite{Bayar:2022dqa}, though the widths become larger than the one determined by LHCb for $\chi_{c0}(3930)$ in $B^+\to D^+D^-K^+$, $\Gamma=17.4\pm5.1\pm0.8$~MeV~\cite{LHCb:2020pxc}. 
In all three scenarios, no new poles appear when the light channel is added. 

\begin{table}[h!]
\caption{Masses $M$ and widths $\Gamma$ (in MeV) of the poles associated with $X(3700)$ and $\chi_{c0}(3930)$ in the three scenarios of Ref.~\cite{Ren:2026kai}. In all cases $\mu=1500$~MeV and $a_{D\bar D}=-0.8$, with $a_{\eta\eta}=-0.8$ and $v_\eta=200$  when $\eta\eta$ is included [$v_\eta$ is a constant amplitude for $D\bar D\to\eta\eta$ chosen to get a width for $X(3700)$].}
\label{tab:ren}
\begin{ruledtabular}
\begin{tabular}{lccccccc}
Scenario & Channels & $a_{D_s\bar D_s}$ & \multicolumn{2}{c}{$X(3700)$} & & \multicolumn{2}{c}{$\chi_{c0}(3930)$}\\
\cline{4-5}\cline{7-8}
 & & & $M$ & $\Gamma$ & & $M$ & $\Gamma$\\
\hline
I   & $D\bar D$, $D_s\bar D_s$            & $-1.58$ & $3725.4$ & --     & & $3930.4$ & $13.7$\\
II  & $D\bar D$, $D_s\bar D_s$, $\eta\eta$ & $-1.58$ & $3723.1$ & $21.6$ & & $3903.6$ & $82.3$\\
III & $D\bar D$, $D_s\bar D_s$, $\eta\eta$ & $-1.40$ & $3724.1$ & $26.2$ & & $3931.4$ & $44.6$\\
\end{tabular}
\end{ruledtabular}
\end{table}

To summarize, this work is inspired by the following outcomes of some former experimental and theoretical works:
\begin{itemize}
    \item The finding of a $0^+$ state generated by the dynamics of open charm pseudoscalar mesons~\cite{Bayar:2022dqa} and of another one, with same quantum numbers and similar mass, by dynamics of open charm vector mesons~\cite{Molina:2009ct}.

    \item The evidence of structures found in the experimental data~\cite{LHCb:2020pxc,LHCb:2022aki,LHCb:2022dvn} on the invariant masses of the $D^+ D^-$ and $D_s^+ D_s^-$ systems, identified as scalar states with masses differing by about 30 MeV. 
\end{itemize}
Coupling the systems studied in Refs.~\cite{Bayar:2022dqa,Molina:2009ct} leads naturally to continuation of the existence of the two states found in each of the systems. It is important to add that the parameters used in the previous works are kept almost the same and it is found that the resulting amplitudes describe the data  well. The interpretation presented by our work suggests that the determination of higher statistical data can be useful to resolve the existence of two states: $\chi_{c0}(3930)$ and $\chi_{c0}(3960)$.
\begin{acknowledgments}
The authors are grateful to Eulogio Oset for reading the manuscript and providing useful comments. F.C.S. gratefully acknowledges the support received from the S\~ao Paulo Research Foundation (FAPESP), Brazil, (Grant numbers: 2024/19103-9 and 2026/04916-0). A. M. T. also thanks the support from FAPESP (Grant number 2025/20068-6).
This study was financed in part by the Coordena\c c\~ao de Aperfei\c coamento de Pessoal de N\'ivel Superior – Brasil (CAPES) – Finance Code 001.
 We thank CNPq (K.P.K.: Grants No. 407437/2023-1 and No. 306461/2023-4; A.M.T: Grant No. 304510/2023-8), and CNPq/FAPERJ under the Project INCT-F\'{\i}sica Nuclear e Aplica\c c\~oes (Contract No. 408419/2024-5).
\end{acknowledgments}

\bibliographystyle{apsrev4-1}

\bibliography{refFernando}

\newpage
\appendix
\section{$S$-wave projection of the $PP\to VV$ amplitude}
\label{appendix:s-wave}
In this appendix we give the details of the derivation of Eq.~\eqref{eq:VPV} from Eq.~\eqref{eq:VPV-covariant}. As discussed in Sec.~II, the $PP\to VV$ transition is evaluated at the upper threshold involved, which, for the channels considered here, is always the $V_b\bar V_b$ one. At this threshold the vector mesons are at rest, $p_3=p_4=(m_{V,b},\vec 0)$, and their polarization vectors have only spatial components. Each of the two anomalous vertices of Eq.~\eqref{eq:lagrangians} then contains the time derivative of the outgoing vector field, which brings a factor $m_{V,b}$, and the vector product of its polarization with the momentum $\vec q$ of the exchanged meson. The product of the two vertices, summed over the polarizations of the exchanged vector, gives
\begin{equation}
  m_{V,b}^2\,(\vec\varepsilon_3^{\,*}\times\vec q)\cdot(\vec\varepsilon_4^{\,*}\times\vec q)
  =m_{V,b}^2\bigl[\vec q^{\,2}\,\vec\varepsilon_3^{\,*}\cdot\vec\varepsilon_4^{\,*}-(\vec\varepsilon_3^{\,*}\cdot\vec q)(\vec\varepsilon_4^{\,*}\cdot\vec q)\bigr],
  \label{eq:cross-product}
\end{equation}
which is the structure of Eq.~\eqref{eq:VPV-covariant}. Moreover, since $\sqrt s=2m_{V,b}$, the energy transferred is $q^0=\sqrt s/2-m_{V,b}=0$ and $\vec q=\vec p_1$, so that $t=-\vec q^{\,2}$ and $\vec q^{\,2}=p_a^2$, the squared momentum of the pseudoscalar mesons. At threshold $p_a^2=m_{V,b}^2-m_{P,a}^2$, which reproduces the value of $t_*$ given in Eq.~\eqref{eq:approx}. The only angular dependence of Eq.~\eqref{eq:VPV-covariant} is therefore in the direction $\hat q$ of the pseudoscalar momentum, and its projection on $S$ wave amounts to keeping the part of $(\vec\varepsilon_3^{\,*}\cdot\vec q)(\vec\varepsilon_4^{\,*}\cdot\vec q)$ with orbital angular momentum $L=0$.
To project Eq.~\eqref{eq:VPV-covariant} on $S$ wave, we use spherical components, $v_\mu$ with $\mu=0,\pm1$, for which $\vec a\cdot\vec b=\sum_\mu(-1)^\mu a_\mu b_{-\mu}$ and $q_\mu=\sqrt{4\pi/3}\,|\vec q|\,Y_{1\mu}(\hat q)$, so that
\begin{equation}
  (\vec\varepsilon_3^{\,*}\cdot\vec q)(\vec\varepsilon_4^{\,*}\cdot\vec q)
  =\frac{4\pi}{3}\,\vec q^{\,2}\sum_{\mu\nu}(-1)^{\mu+\nu}\,\varepsilon^*_{3,-\mu}\,\varepsilon^*_{4,-\nu}\,
  Y_{1\mu}(\hat q)\,Y_{1\nu}(\hat q).
\end{equation}
The product of the two spherical harmonics~\cite{Rose:1957}
\begin{equation}
  \label{eq:Ylm-product}
  Y_{1\mu}(\hat q)\,Y_{1\nu}(\hat q)=\sum_{L=0,2}\sqrt{\frac{9}{4\pi(2L+1)}}\;
  \langle 1\,0\,1\,0|L\,0\rangle\,\langle 1\,\mu\,1\,\nu|L\,M\rangle\,Y_{LM}(\hat q)
\end{equation}
separates a term with $L=0$ from a term with $L=2$, the latter contributing to $V\bar V$ states in $D$ wave, which we do not consider. Using
\begin{equation}
  \langle1\,0\,1\,0|0\,0\rangle=\frac{-1}{\sqrt{3}}, \quad \langle1\,\mu\,1\,\nu|0\,0\rangle=(-1)^{1-\mu}\delta_{\nu,-\mu}\frac{1}{\sqrt{3}} \quad \text{and} \quad Y_{00}=\frac{1}{\sqrt{4\pi}},
\end{equation}
the $L=0$ term gives
\begin{equation}
q_\mu q_\nu\to\frac{\vec q^{\,2}}{3}(-1)^\mu\delta_{\nu,-\mu},
\end{equation}
that is,
\begin{equation}
  (\vec\varepsilon_3^{\,*}\cdot\vec q)(\vec\varepsilon_4^{\,*}\cdot\vec q)\to\frac{\vec q^{\,2}}{3}\,\vec\varepsilon_3^{\,*}\cdot\vec\varepsilon_4^{\,*}.
\end{equation}
Consequently, the bracket in Eq.~\eqref{eq:VPV-covariant} becomes $\frac23\,\vec q^{\,2}\,\vec\varepsilon_3^{\,*}\cdot\vec\varepsilon_4^{\,*}$ and, with $\vec q^{\,2}=p_a^2$, the $S$-wave part of Eq.~\eqref{eq:VPV-covariant} reads
\begin{equation}
  V^X_{ab}\to-\frac{g_{VVP}^2}{3}\,p_a^2\,m_{V,b}^2\,\mathcal C^X_{ab}\,\mathcal P_X(m_{P,a};m_{V,b})\;\vec\varepsilon_3^{\,*}\cdot\vec\varepsilon_4^{\,*},
\end{equation}
which, summed over the exchanged mesons $X$, gives Eq.~\eqref{eq:VPV}.

  \section{Statistical analysis}
\label{sec:statistics}
In this appendix we give the details of the joint fit to the LHCb data discussed in Sec.~\ref{sec:results}. We use the $D^+D^-$ invariant-mass distribution of Ref.~\cite{LHCb:2020pxc} between 3870 and 4001~MeV, with 28 bins, and the $D_s^+D_s^-$ distribution of Ref.~\cite{LHCb:2022aki} between 3920 and 4780~MeV, with 43 bins of 20~MeV, which gives a total of 71 bins. 

The theoretical yield $\nu_k$ in the bin $k$ is obtained by integrating Eq.~\eqref{eq:dGdM} over the width of the bin, in the same variable as the data ($M^2$ for $D^+D^-$ and $M$ for $D_s^+D_s^-$). Thus,
\begin{equation}
  \label{eq:yields}
  \nu_k=N\Biggl[\,\frac{\int\limits_{\text{min. bin } k}^{\text{max. bin } k} dM\,d\Gamma_f/dM}{\int dM\,d\Gamma_f/dM}\Biggr],
\end{equation}
where the integrals in the denominators run over the fitted region and $N$ is a normalization determined for each spectrum.

The $D^+D^-$ data are event counts~\cite{LHCb:2020pxc}, for which we use the Poisson deviance, while the $D_s^+D_s^-$ yields are background subtracted~\cite{LHCb:2022aki}, for which we use a $\chi^2$ function, with $\sigma_k$ given by the mean of the asymmetric errors. Denoting by $n_k$ the measured yield in the bin $k$, the function minimized is
\begin{equation}
  \label{eq:objective}
  Q=2\sum_{k\in D\bar D}\Bigl[\nu_k-n_k+n_k\ln\frac{n_k}{\nu_k}\Bigr]
  +\sum_{k\in D_s\bar D_s}\Bigl(\frac{\nu_k-n_k}{\sigma_k}\Bigr)^2 .
\end{equation}
The free parameters are the four subtraction constants, the phase of $\beta_V$ in Eq.~\eqref{eq:weights} and the normalization $N$ of Eq.~\eqref{eq:yields}. The best fit gives $Q=135.3$ ($52.8$ from the $D^+D^-$ data and $82.5$ from the $D_s^+D_s^-$ data) for 71 bins.
For comparison, fixing $\beta_V=+1$ or $\beta_V=-1$ gives $Q=220.5$ and $Q=194.5$, respectively, which shows that the data favor a nontrivial relative phase between the production of pseudoscalar and vector mesons.
\end{document}